\pdfoutput=1
\documentclass[12pt,a4paper]{article}
\usepackage[T1]{fontenc}
\usepackage[utf8]{inputenc}
\usepackage{lmodern}
\usepackage{textcomp}
\usepackage{amsmath,amssymb}
\usepackage[margin=25mm]{geometry}
\usepackage{setspace}
\usepackage{graphicx}
\usepackage{longtable,booktabs,array,calc,needspace}
\usepackage[font={small,stretch=1.0},labelformat=empty]{caption}
\usepackage{microtype}
\usepackage{xurl}
\usepackage[hidelinks,hypertexnames=false]{hyperref}
\usepackage{newunicodechar}
\providecommand{\tightlist}{\setlength{\itemsep}{0pt}\setlength{\parskip}{0pt}}
\newunicodechar{−}{\ensuremath{-}}
\newunicodechar{×}{\ensuremath{\times}}
\newunicodechar{≈}{\ensuremath{\approx}}
\newunicodechar{≤}{\ensuremath{\le}}
\newunicodechar{≥}{\ensuremath{\ge}}
\newunicodechar{±}{\ensuremath{\pm}}
\newunicodechar{→}{\ensuremath{\rightarrow}}
\newunicodechar{·}{\ensuremath{\cdot}}
\newunicodechar{∈}{\ensuremath{\in}}
\newunicodechar{⊗}{\ensuremath{\otimes}}
\newunicodechar{⟨}{\ensuremath{\langle}}
\newunicodechar{⟩}{\ensuremath{\rangle}}
\newunicodechar{‖}{\ensuremath{\|}}
\newunicodechar{ᵀ}{\ensuremath{^{\mathsf T}}}
\newunicodechar{²}{\textsuperscript{2}}
\newunicodechar{³}{\textsuperscript{3}}
\newunicodechar{√}{\ensuremath{\surd}}
\newunicodechar{∞}{\ensuremath{\infty}}
\newunicodechar{÷}{\ensuremath{\div}}
\newunicodechar{≠}{\ensuremath{\neq}}
\newunicodechar{α}{\ensuremath{\alpha}}
\newunicodechar{β}{\ensuremath{\beta}}
\newunicodechar{γ}{\ensuremath{\gamma}}
\newunicodechar{δ}{\ensuremath{\delta}}
\newunicodechar{ε}{\ensuremath{\varepsilon}}
\newunicodechar{ζ}{\ensuremath{\zeta}}
\newunicodechar{η}{\ensuremath{\eta}}
\newunicodechar{θ}{\ensuremath{\theta}}
\newunicodechar{ι}{\ensuremath{\iota}}
\newunicodechar{κ}{\ensuremath{\kappa}}
\newunicodechar{λ}{\ensuremath{\lambda}}
\newunicodechar{μ}{\ensuremath{\mu}}
\newunicodechar{ν}{\ensuremath{\nu}}
\newunicodechar{ξ}{\ensuremath{\xi}}
\newunicodechar{π}{\ensuremath{\pi}}
\newunicodechar{ρ}{\ensuremath{\rho}}
\newunicodechar{σ}{\ensuremath{\sigma}}
\newunicodechar{τ}{\ensuremath{\tau}}
\newunicodechar{υ}{\ensuremath{\upsilon}}
\newunicodechar{φ}{\ensuremath{\varphi}}
\newunicodechar{χ}{\ensuremath{\chi}}
\newunicodechar{ψ}{\ensuremath{\psi}}
\newunicodechar{ω}{\ensuremath{\omega}}
\newunicodechar{Γ}{\ensuremath{\Gamma}}
\newunicodechar{Δ}{\ensuremath{\Delta}}
\newunicodechar{Θ}{\ensuremath{\Theta}}
\newunicodechar{Λ}{\ensuremath{\Lambda}}
\newunicodechar{Ξ}{\ensuremath{\Xi}}
\newunicodechar{Π}{\ensuremath{\Pi}}
\newunicodechar{Σ}{\ensuremath{\Sigma}}
\newunicodechar{Φ}{\ensuremath{\Phi}}
\newunicodechar{Ψ}{\ensuremath{\Psi}}
\newunicodechar{Ω}{\ensuremath{\Omega}}

\begin{document}
\begin{center}
{\Large\bfseries Tone transfer, bit depth and the lesion-detectability cost of presentation processing in simulated for-processing mammograms\par}
\vspace{1.2em}
{\large Rana Saad$^{1}$, Achraf Toufah$^{1}$ and Moulay Youssef El Hafidi$^{1,*}$\par}
\vspace{0.6em}
{\small $^{1}$Qanary Inc., 1111B South Governors Avenue, \#24429, Dover, Delaware 19904, United States\\
$^{*}$Corresponding author: \href{mailto:myelhafidi@qanary.net}{myelhafidi@qanary.net}\par}
\end{center}
\vspace{0.6em}
{\small\setstretch{1.0}
\noindent\textbf{ORCID:} R. Saad 0009-0005-5806-2604; A. Toufah 0009-0006-6802-3905; M. Y. El Hafidi 0000-0001-7413-3293\par\smallskip
\par}
\begin{abstract}
\textbf{Purpose:} Mammography artificial intelligence learns almost only from for-presentation images, and the cost of their processing is commonly attributed to reduced dynamic range. We measured that cost for lesion detection, step by step, on identical exposures.

\textbf{Approach:} Patches from 1,200 simulated mammograms (M-SYNTH; half with a spiculated mass of 5 mm radius; 352 for testing) were read as detector-linear data and after logarithmic attenuation, percentile windowing and 8-bit quantization. Classifiers on fixed image features were trained on each form. The registered primary endpoint was the paired difference in area under the receiver operating characteristic curve (AUC) for the classifier selected on validation.

\textbf{Results:} The selected classifier reached an AUC of 0.935 on linear and 0.917 on processed data (difference 0.018, 95\% confidence interval 0.007 to 0.030, p = 0.002), less than half the registered minimum detectable effect of 0.041. Two other classifiers lost nothing measurable. Eight-bit linear storage changed the AUC by −0.0003 (−0.0008 to +0.0002), and no step changed it by more than 0.005. A lesion contrast that needs no training was no lower after processing (0.942 against 0.930). Simulated quantum kernels were level with the best classical kernel on both forms.

\textbf{Conclusions:} For this mass, presentation processing leaves the lesion information in the image, and a reader trained on processed images uses it. What must be controlled is the match between the forms used in training and in deployment, which calls for a record of the processing applied rather than for more bits.
\end{abstract}
\clearpage
\hypertarget{introduction}{%
\section{1. Introduction}\label{introduction}}

Screening mammography produces two images per exposure {[}1, 2{]}. The detector delivers a for-processing image whose pixel values are approximately linear in detected quanta. The acquisition workstation then applies a proprietary presentation chain, typically a logarithmic or similar tone transfer, local and global contrast operations, windowing, often sharpening, and a reduction to display bit depth, and emits a for-presentation image {[}3{]}. Radiologists read the second image, archives keep it, and essentially every public mammography dataset distributes it, most often with 8 bits.

That this chain changes what human readers see is established. Radiologists' lesion detection differed between processing algorithms applied to the same raw acquisitions {[}4{]}, degraded image quality reduced the detection of calcifications {[}5{]}, and detectability against anatomical background depends on the power spectrum of the displayed image {[}6{]}. Quantitative imaging has met the question from the side of measurement. Volumetric density estimation starts from the detector-linear image {[}7{]}; post-processing shifts area-based density estimates {[}8{]} and measures of parenchymal texture {[}9{]}; a network can re-create raw mammograms from processed ones closely enough to recover both {[}10{]}; and a breast-region segmentation model has been built for both forms across six vendors {[}11{]}.

Deep-learning systems for cancer detection have taken the processing state of their training images as given. The large reader-level studies {[}12--14{]} and the reviews that frame them {[}15{]} use clinical archives, which keep the for-presentation image. A cost of processing would show only indirectly, when a model meets images from other equipment and other processing {[}16, 17{]}. Bit depth, the component most often blamed, has been examined mainly outside mammography: 8 bits in place of 16 left nuclear segmentation in fluorescence micrographs essentially unchanged {[}18{]} and made no significant difference on chest radiographs across three tasks and three architectures {[}19{]}, while the intensity window applied before quantization mattered at least as much as the number of levels {[}20{]}.

None of these studies separates the steps of the chain on the same exposures with the detector-linear image at hand. In-silico cohorts make that possible. The Virtual Imaging Clinical Trial for Regulatory Evaluation (VICTRE) pipeline {[}21{]} and the M-SYNTH dataset derived from it {[}22{]} supply for-processing images with known lesion presence, known exposure physics and no vendor processing. We used them to ask what a presentation chain costs a reader that is trained on its output, which step carries the cost, and whether anything is lost that knowledge of the chain could not restore.

\hypertarget{contributions}{%
\subsection{1.1 Contributions}\label{contributions}}

\begin{itemize}
\tightlist
\item
  A registered comparison on identical exposures: the chain cost the selected reader 0.018 in area under the receiver operating characteristic curve (AUC) and two other readers nothing measurable.
\item
  A pre-specified test of the steps: 8-bit linear storage was free within a narrow interval, and neither the logarithm nor the window changed detection measurably.
\item
  Two checks of the image itself, the analytic inversion of the logarithm and a lesion contrast that needs no training, both of which show that the lesion survives the chain.
\item
  A registered comparison of simulated quantum kernels with classical kernels at the same input, on both forms.
\item
  Released patches, splits, code, per-case scores and registration documents.
\end{itemize}

\hypertarget{methods}{%
\section{2. Methods}\label{methods}}

\hypertarget{registration}{%
\subsection{2.1 Registration}\label{registration}}

The design was registered internally before the primary run. A dated document fixes the cohort, the two image forms, the readers, the splits, the power rule, the statistics and the attribution audit of the quantum arms. An amendment, approved before any model was trained on the patch set used here, fixed that patch set, the tests of the processing steps, the margin for 8-bit storage and the control away from the lesion. Both documents are released with the code; neither was lodged in a public registry. In this paper, `registered' refers to the first document and `pre-specified' to the amendment. All other analyses are descriptive and are labeled as such. Deviations are listed in Appendix A.

\hypertarget{cohort-and-patches}{%
\subsection{2.2 Cohort and patches}\label{cohort-and-patches}}

M-SYNTH (Food and Drug Administration Regulatory Science Tool RST24AI06.01) is a public dataset of Monte Carlo projections of virtual breasts, released under CC0 {[}22--24{]}. We used 1,200 different phantoms: 150 lesion-present and 150 lesion-absent phantoms in each of four breast densities (fatty, scattered, heterogeneously dense, dense), half of each group at the lowest and half at the highest dose that the dataset offers for that density. The lesion is a spiculated mass of 5.0 mm radius, the smallest available, at lesion density 1.06. One patch of 256 × 256 pixels (21.8 mm) was cut per phantom at the native pitch of 0.085 mm, centered on the lesion. Each lesion-absent patch takes the position of a lesion-present patch of the same density, dose and split part, so position carries no information about the label. The headers of all 1,200 images state the presentation intent as FOR PROCESSING.

The distributed pixel value is the open-field signal divided by the detected signal, scaled to 16 bits for each image {[}24{]}. We used its reciprocal, the detected signal relative to the open field, which is linear in exposure. The conversion is one-to-one in every patch. The registered comparison was also run on the distributed values without conversion.

The task is lesion-present against lesion-absent at a known location; it is neither whole-image detection nor localization. The study uses simulated data only. No human subjects or patient data were involved, and no ethics approval was required.

\hypertarget{image-forms}{%
\subsection{2.3 Image forms}\label{image-forms}}

Both forms come from the same patch of the same exposure (Fig. 1). The linear form is the detected signal with 16 bits. The processed form applies a representative presentation chain to it: logarithmic attenuation, \(-\log\big((I+1)/(M+1)\big)\), where M is the largest value I in the patch; a window between the 1st and 99.5th percentiles of the patch; and quantization to 8 bits. Like a clinical for-presentation image, it reverses the gray scale, so that dense tissue and the mass are bright. The chain contains no sharpening, which was scored separately (Section 2.7).

\begin{figure}[!htbp]
\centering
\includegraphics[width=\linewidth,height=0.58\textheight,keepaspectratio]{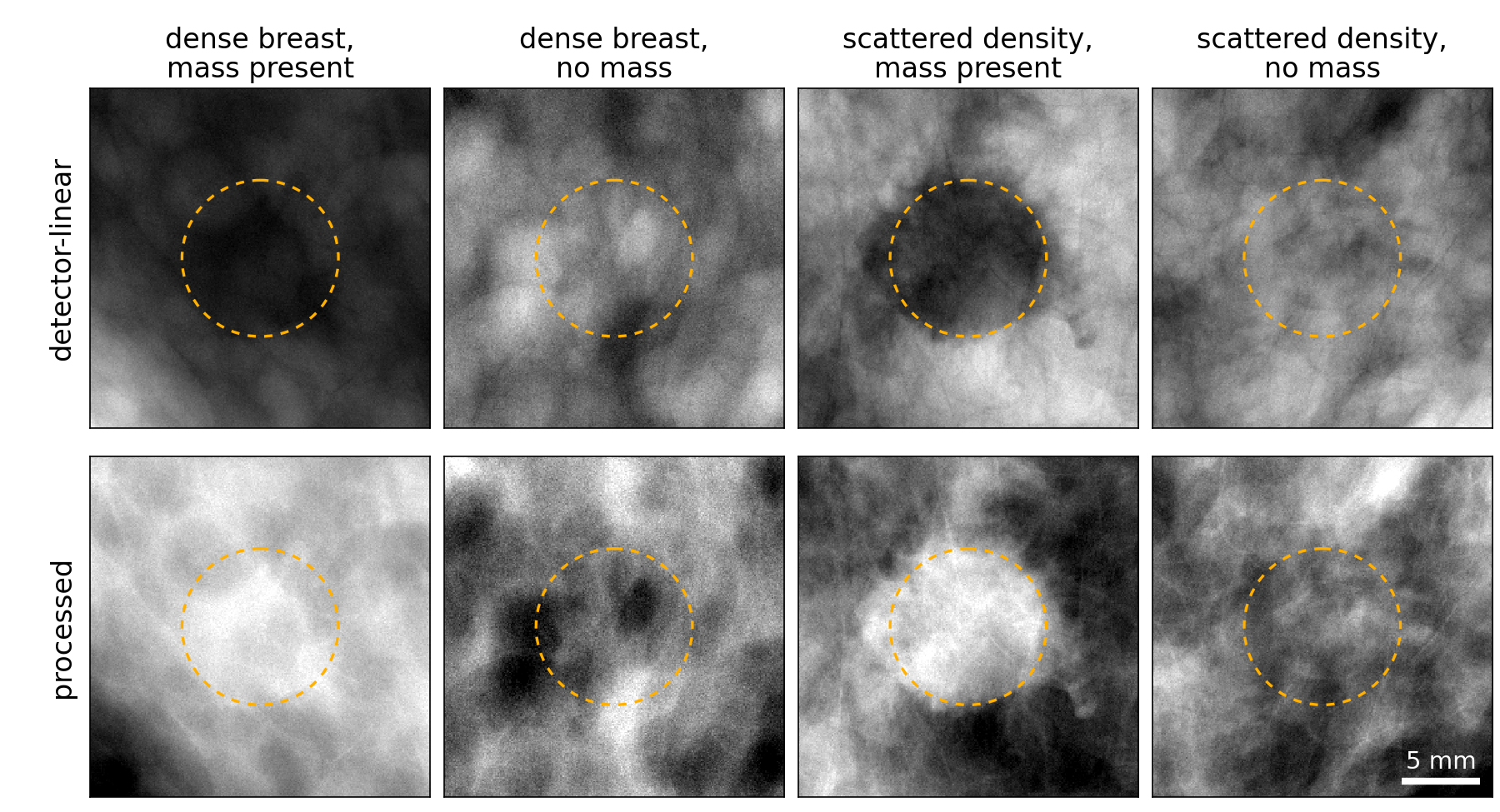}
\caption*{\textbf{Figure 1.} The two image forms. Test patches of 21.8 mm, two lesion-present and two lesion-absent, as detector-linear data (top) and after the presentation chain (bottom); each patch is shown between its own minimum and maximum, as the readers receive it. The dashed circle has the radius of the mass (5.0 mm) and marks the same position in both forms.}
\end{figure}

\hypertarget{readers}{%
\subsection{2.4 Readers}\label{readers}}

Each patch was scaled between its minimum and maximum and described by 39 fixed features: intensity moments and percentiles, Laplacian and gradient statistics, difference-of-Gaussian responses at five scales, center-against-surround contrast and four spectral band ratios. Because of the scaling, the two forms differ in their transfer function and not in overall level. Three classifiers were trained on the standardized features, separately for each form: a support vector machine with a radial basis function (RBF) kernel (20 configurations), histogram gradient boosting (6) and logistic regression (4). Configurations were chosen on validation AUC. The registered rule takes as the reader of the primary comparison the classifier with the highest validation AUC on the linear form, which was the support vector machine. The other two are reported beside it.

\hypertarget{splits-and-power}{%
\subsection{2.5 Splits and power}\label{splits-and-power}}

The split was fixed before training and stratified on density, dose and label. Each of the 16 strata of 75 phantoms contributes 42 phantoms to training, 11 to validation and 22 to test: 672, 176 and 352 in all, balanced between the labels. The registered minimum detectable difference in AUC is 0.0406 (80\% power, two-sided, paired; baseline AUC 0.85, correlation 0.75 between the two AUC estimates, 360 test cases). The registration calls a comparison interpretable if this value is smaller than the headroom, one minus the AUC on the linear form; the headroom was 0.065. At the observed AUC, the observed correlation (0.92) and 352 test cases, the detectable difference is 0.015.

\hypertarget{statistics}{%
\subsection{2.6 Statistics}\label{statistics}}

The test split was scored once per reader for the primary endpoint. AUCs on the same cases were compared with the paired DeLong test {[}25{]}. Two resampling checks accompany the primary comparison: a bootstrap of the test cases for the two fitted models (2,000 replicates, stratified by label) and 200 refits on bootstrap samples of the training cases, with the same cases for both forms. The Benjamini--Hochberg procedure {[}26{]} was applied to the six registered p-values, the primary comparison and five quantum contrasts. Intervals are 95\% confidence intervals (CIs).

\hypertarget{processing-steps-and-inversion}{%
\subsection{2.7 Processing steps and inversion}\label{processing-steps-and-inversion}}

The steps were applied to the linear patch alone or in sequence: 8-bit quantization; the logarithm at full precision, with 12 bits and with 8 bits; the logarithm and the window at full precision; and the full chain. The logarithm was also inverted analytically, from full precision and from 8 bits. The reader was retrained on each variant with the configurations of the primary comparison, and each variant was compared with the linear form by a paired DeLong test. Three tests were pre-specified. Eight-bit linear storage passes if the lower 95\% limit of its difference from the linear form lies above −0.0406. The logarithm alone and its inversion from 8 bits are tested for a difference, with Holm adjustment over these two. The other comparisons are descriptive, as are three chains with unsharp masking between the window and the quantization. The step program rounds in its last 8-bit step, whereas the registered processed form truncates; both are reported. The steps were run with the reader of the primary comparison and with gradient boosting.

\hypertarget{controls}{%
\subsection{2.8 Controls}\label{controls}}

Three controls precede the primary comparison: whole-image statistics must predict the label with an AUC below 0.60; density and dose alone must give about 0.50; and a boosting reader, trained and tested on patches 300 pixels away from the lesion position in the same images, must stay below 0.60 on both forms.

As a measure that needs no training, we computed a lesion contrast on the scaled test patches: the mean of a disk with the radius of the mass at the patch center minus the mean of a ring around it (80 to 120 pixels from the center). Its sign is fixed by the physics: the mass is dark in the detected signal and bright after the chain. This analysis is descriptive.

\hypertarget{secondary-endpoints}{%
\subsection{2.9 Secondary endpoints}\label{secondary-endpoints}}

A random forest (500 trees) recovered the four-level density label from the features of each form. The registered quality index needed tube load, compressed thickness and organ dose, which M-SYNTH does not give. In its place, seven whole-image statistics of the distributed values were used to predict, by cross-validation, which test cases a boosting reader misclassifies. Sensitivity was taken at the threshold with the highest sensitivity among those with at least 90\% specificity on the test split.

\hypertarget{quantum-kernels}{%
\subsection{2.10 Quantum kernels}\label{quantum-kernels}}

Quantum-kernel support vector machines were evaluated on the first eight principal components of the 39 features (94\% of the variance on the linear and 93\% on the processed form). Three feature maps were compared at bandwidths of \(\pi/8\), \(\pi/4\), \(\pi/2\), \(\pi\) and \(2\pi\): angle encoding without entanglement, and ZZ feature maps {[}27{]} with two repetitions and nearest-neighbor or all-to-all entanglement. Kernel, bandwidth and regularization were chosen on validation. The comparators at the same input were an RBF support vector machine with the same number of configurations (60), logistic regression, a random forest, gradient boosting, k-nearest neighbors and the closed-form classical kernel matched to the quantum map and its bandwidth {[}28{]}; linear, polynomial and Laplacian kernels were added descriptively. Every quantum value is an exact classical statevector simulation of an 8-qubit circuit; no quantum hardware was used.

\hypertarget{use-of-ai-tools}{%
\subsection{2.11 Use of AI tools}\label{use-of-ai-tools}}

Assistants based on large language models (Claude, Anthropic) were used under the authors' supervision to write and check the patch preparation, re-analysis and figure code, to edit and restructure text, to check references and quoted numbers, and to prepare the submission files. The patch set was checked case by case against the image headers, and the main results were recalculated with separate code. The authors reviewed the content and take full responsibility for it.

\hypertarget{results}{%
\section{3. Results}\label{results}}

\hypertarget{controls-1}{%
\subsection{3.1 Controls}\label{controls-1}}

All controls passed. Whole-image statistics predicted the label with an AUC of 0.519, and density and dose alone with 0.500. Away from the lesion position the boosting reader stayed at chance on both forms (0.508, 95\% CI 0.448 to 0.569, on the linear form; 0.508, 0.447 to 0.568, on the processed form). The mass is what the readers detect.

\hypertarget{linear-against-processed-images}{%
\subsection{3.2 Linear against processed images}\label{linear-against-processed-images}}

The reader of the primary comparison reached an AUC of 0.935 on the linear and 0.917 on the processed form (Table 1, Fig. 2a), a paired difference of +0.018 (95\% CI +0.007 to +0.030, p = 0.002; adjusted p = 0.014). The bootstrap of the test cases gave +0.007 to +0.031, and the linear form was ahead in 199 of 200 training resamples (mean difference +0.017, standard deviation 0.007). The loss is consistent for this reader but small: it is less than half of the registered detectable effect, and it is measurable because the two sets of scores are strongly correlated (0.92). The other two readers did not lose accuracy on the processed form; their differences were −0.009 for boosting and −0.005 for logistic regression, and their intervals exclude losses larger than 0.007 and 0.003.

\needspace{16\baselineskip}

\textbf{Table 1.} Test AUC of each reader on the two image forms (352 patches, 176 lesion-present), each reader trained and selected on its own form. Difference: linear minus processed, paired DeLong test.

{\footnotesize\setstretch{1.05}\setlength{\tabcolsep}{4pt}\begin{longtable}[]{@{}
  >{\raggedright\arraybackslash\hspace{0pt}}p{(\columnwidth - 8\tabcolsep) * \real{0.2479}}
  >{\raggedright\arraybackslash\hspace{0pt}}p{(\columnwidth - 8\tabcolsep) * \real{0.1653}}
  >{\raggedright\arraybackslash\hspace{0pt}}p{(\columnwidth - 8\tabcolsep) * \real{0.2314}}
  >{\raggedright\arraybackslash\hspace{0pt}}p{(\columnwidth - 8\tabcolsep) * \real{0.2314}}
  >{\raggedright\arraybackslash\hspace{0pt}}p{(\columnwidth - 8\tabcolsep) * \real{0.1240}}@{}}
\toprule\noalign{}
\begin{minipage}[b]{\linewidth}\raggedright\hspace{0pt}\ignorespaces 
Reader
\end{minipage} & \begin{minipage}[b]{\linewidth}\raggedright\hspace{0pt}\ignorespaces 
Linear, AUC {[}95\% CI{]}
\end{minipage} & \begin{minipage}[b]{\linewidth}\raggedright\hspace{0pt}\ignorespaces 
Processed, AUC {[}95\% CI{]}
\end{minipage} & \begin{minipage}[b]{\linewidth}\raggedright\hspace{0pt}\ignorespaces 
Difference {[}95\% CI{]}
\end{minipage} & \begin{minipage}[b]{\linewidth}\raggedright\hspace{0pt}\ignorespaces 
\emph{p}
\end{minipage} \\
\midrule\noalign{}
\endhead
\bottomrule\noalign{}
\endlastfoot
Support vector machine (registered primary) & 0.935 {[}0.910, 0.961{]} & 0.917 {[}0.887, 0.947{]} & +0.018 {[}+0.007, +0.030{]} & 0.002 \\
Gradient boosting & 0.921 {[}0.892, 0.950{]} & 0.930 {[}0.904, 0.956{]} & −0.009 {[}−0.024, +0.006{]} & 0.25 \\
Logistic regression & 0.937 {[}0.912, 0.962{]} & 0.942 {[}0.918, 0.966{]} & −0.005 {[}−0.011, +0.002{]} & 0.18 \\
\end{longtable}}

The difference of the primary reader can be traced to one choice on the validation split. For the registered processed form, which truncates in its last step, validation selected a regularization constant C of 1 and a kernel coefficient \(\gamma\) of 0.05. For the same chain with rounding, it selected 10 and 0.005, the values it also chose for the logarithm alone, and the test AUC was 0.939, which is 0.004 above the linear form (Table 2).

At a specificity of at least 90\%, the primary reader found 144 of 176 masses on the linear form (sensitivity 0.818 at specificity 0.932) and 142 of 176 on the processed form (0.807 at 0.915). On the distributed values without conversion, the registered program selected logistic regression and gave 0.943 against 0.940 (+0.003, −0.003 to +0.008), so the conclusion does not depend on the conversion.

\hypertarget{processing-steps}{%
\subsection{3.3 Processing steps}\label{processing-steps}}

No step carried a cost of its own (Table 2, Fig. 2b). With the reader of the primary comparison, 8-bit linear storage changed the AUC by −0.0003 (−0.0008 to +0.0002), far inside the pre-specified margin of −0.0406. The logarithm changed it by −0.003 (−0.009 to +0.003; Holm-adjusted p = 0.76), at full precision as with 12 or 8 bits. Adding the window gave +0.005, and the full chain with rounding +0.004; their intervals include zero. With boosting, every variant was nominally at or above the linear form (+0.004 to +0.012), and the 8-bit test passed as well.

\needspace{17\baselineskip}

\textbf{Table 2.} Processing steps: test AUC and difference from the linear 16-bit form (variant minus linear, paired DeLong 95\% CI), with the reader of the primary comparison and with gradient boosting. Pre-specified tests are marked †; the others are descriptive.

{\footnotesize\setstretch{1.05}\setlength{\tabcolsep}{4pt}\begin{longtable}[]{@{}
  >{\raggedright\arraybackslash\hspace{0pt}}p{(\columnwidth - 8\tabcolsep) * \real{0.2250}}
  >{\raggedright\arraybackslash\hspace{0pt}}p{(\columnwidth - 8\tabcolsep) * \real{0.1667}}
  >{\raggedright\arraybackslash\hspace{0pt}}p{(\columnwidth - 8\tabcolsep) * \real{0.2083}}
  >{\raggedright\arraybackslash\hspace{0pt}}p{(\columnwidth - 8\tabcolsep) * \real{0.1917}}
  >{\raggedright\arraybackslash\hspace{0pt}}p{(\columnwidth - 8\tabcolsep) * \real{0.2083}}@{}}
\toprule\noalign{}
\begin{minipage}[b]{\linewidth}\raggedright\hspace{0pt}\ignorespaces 
Variant
\end{minipage} & \begin{minipage}[b]{\linewidth}\raggedright\hspace{0pt}\ignorespaces 
Support vector machine: AUC
\end{minipage} & \begin{minipage}[b]{\linewidth}\raggedright\hspace{0pt}\ignorespaces 
Difference {[}95\% CI{]}
\end{minipage} & \begin{minipage}[b]{\linewidth}\raggedright\hspace{0pt}\ignorespaces 
Gradient boosting: AUC
\end{minipage} & \begin{minipage}[b]{\linewidth}\raggedright\hspace{0pt}\ignorespaces 
Difference {[}95\% CI{]}
\end{minipage} \\
\midrule\noalign{}
\endhead
\bottomrule\noalign{}
\endlastfoot
Linear, 16 bits (reference) & 0.935 & & 0.921 & \\
Linear, 8 bits † & 0.935 & −0.0003 {[}−0.0008, +0.0002{]} & 0.925 & +0.004 {[}−0.002, +0.010{]} \\
Logarithm, full precision † & 0.933 & −0.003 {[}−0.009, +0.003{]} & 0.927 & +0.007 {[}−0.007, +0.020{]} \\
Logarithm, 12 bits & 0.933 & −0.003 {[}−0.009, +0.003{]} & 0.929 & +0.008 {[}−0.005, +0.020{]} \\
Logarithm, 8 bits & 0.933 & −0.003 {[}−0.009, +0.003{]} & 0.930 & +0.009 {[}−0.004, +0.022{]} \\
Logarithm and window & 0.940 & +0.005 {[}−0.004, +0.013{]} & 0.926 & +0.005 {[}−0.010, +0.020{]} \\
Full chain, 8 bits, rounded & 0.939 & +0.004 {[}−0.005, +0.013{]} & 0.933 & +0.012 {[}−0.005, +0.029{]} \\
Logarithm inverted, full precision & 0.935 & 0.0000 & 0.921 & 0.0000 \\
Logarithm inverted from 8 bits † & 0.935 & −0.0001 {[}−0.0005, +0.0004{]} & 0.929 & +0.008 {[}+0.002, +0.014{]} \\
\end{longtable}}

Inverting the logarithm returned the linear result exactly, and inverting it from 8 bits returned it to within 0.0001 for the primary reader (Holm-adjusted p = 0.78). With boosting, the inversion from 8 bits was above the linear form by 0.008 (adjusted p = 0.012), a difference in the direction opposite to a loss. Unsharp masking did not matter: the three sharpened chains gave 0.924 to 0.930 with boosting, against 0.933 without sharpening.

\begin{figure}[!htbp]
\centering
\includegraphics[width=\linewidth,height=0.58\textheight,keepaspectratio]{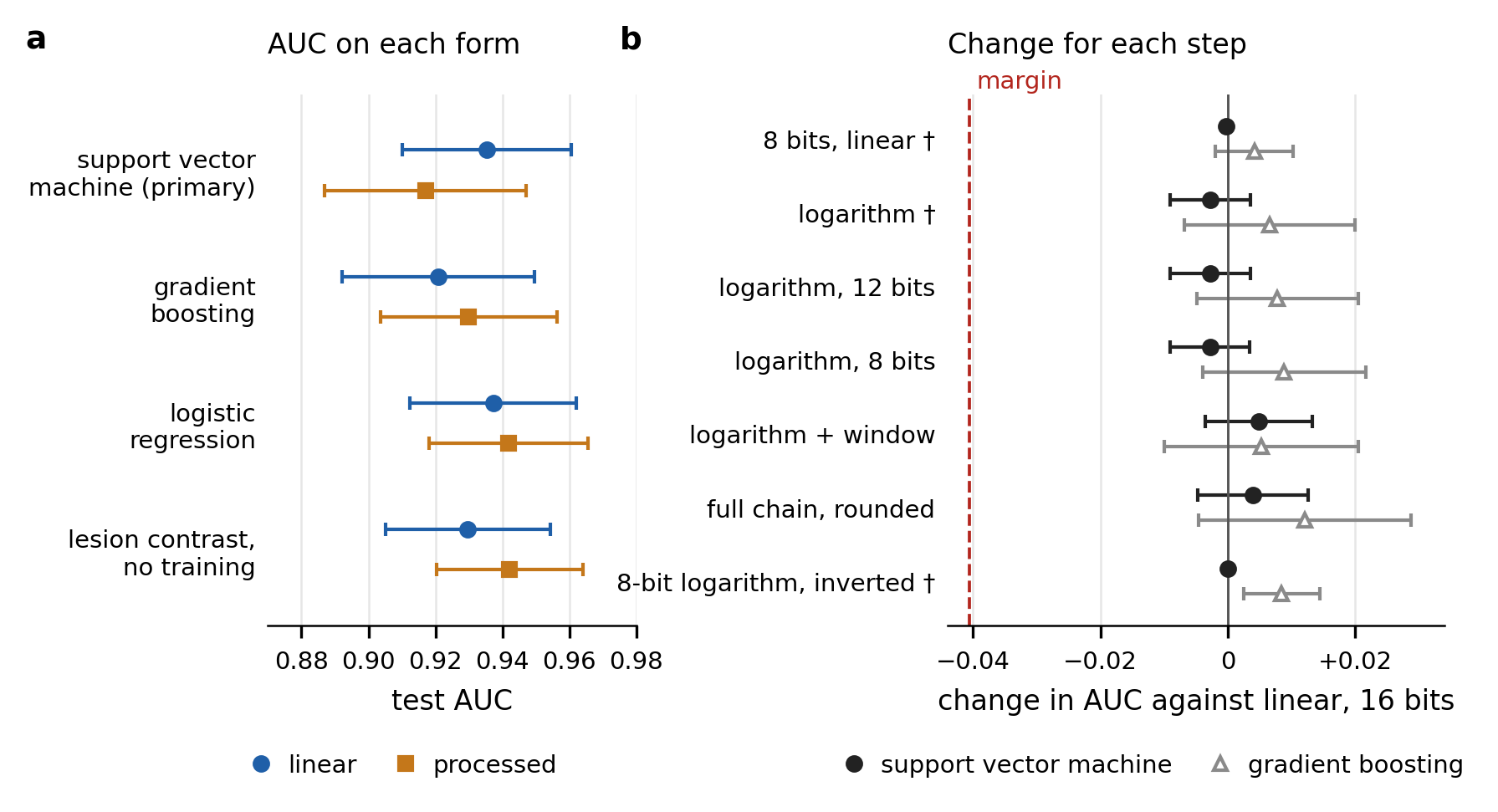}
\caption*{\textbf{Figure 2.} What the chain costs a reader trained on its output. (a) Test AUC of the three readers and of the lesion contrast that needs no training, on linear and processed images, with 95\% intervals. (b) Change in AUC for each processing step against the linear 16-bit form, for the reader of the primary comparison and for gradient boosting, with 95\% intervals; dashed line, the pre-specified margin of −0.0406.}
\end{figure}

\hypertarget{lesion-contrast-without-training}{%
\subsection{3.4 Lesion contrast without training}\label{lesion-contrast-without-training}}

The contrast between the center of the patch and its surroundings separated the classes without any training, with an AUC of 0.930 (0.905 to 0.954) on the linear and 0.942 (0.920 to 0.964) on the processed form. The processed form was ahead by 0.013 (0.006 to 0.019). The chain therefore leaves the contrast of this mass at least as visible to a simple linear measure as it was.

\hypertarget{density-recovery-and-failure-prediction}{%
\subsection{3.5 Density recovery and failure prediction}\label{density-recovery-and-failure-prediction}}

The four density classes were recovered with an accuracy of 0.682 from the linear and 0.713 from the processed form (chance 0.25; difference −0.031, 95\% CI −0.074 to +0.014), with rank correlations of 0.827 and 0.843. Whole-image statistics predicted only weakly which test cases a boosting reader misclassifies (52 of 352): AUC 0.592 (0.516 to 0.669) for the seven statistics of the distributed values and 0.516 (0.442 to 0.590) for two statistics that survive processing. At group level, dose matters: the primary reader reached 0.953 at the highest and 0.920 at the lowest dose on the linear form.

\hypertarget{quantum-kernels-1}{%
\subsection{3.6 Quantum kernels}\label{quantum-kernels-1}}

The best quantum kernel was level with the best classical kernel at the same input on both forms (Table 3): −0.004 (−0.010 to +0.002, p = 0.17) on the linear and +0.0002 (−0.0017 to +0.0022, p = 0.82) on the processed form. The gap did not differ between the forms (p = 0.17). The registered criterion for a quantum gain, a margin over the best classical method at the same input larger than the minimum detectable effect, was not met on either form.

Validation selected angle encoding without entanglement at small bandwidths (\(\pi/8\) on the linear and \(\pi/4\) on the processed form). There the matched closed-form kernel reproduced the quantum kernel's AUC to within 0.0003, so a classical calculation tells in advance how this kernel will behave. The ZZ maps reached 0.912 with nearest-neighbor and 0.836 with all-to-all entanglement on the linear form. Their best values lie at finer bandwidths than the registered grid: in a companion sweep on the validation split, the all-to-all map rose from 0.882 at \(\pi/8\), the smallest registered bandwidth, to 0.944 at \(\pi/32\) {[}29{]}.

\needspace{16\baselineskip}

\textbf{Table 3.} Quantum and classical models at the same eight-dimensional input, and the best classical reader on all 39 features by validation on the linear form; test AUC.

{\small\setstretch{1.05}\setlength{\tabcolsep}{4pt}\begin{longtable}[]{@{}
  >{\raggedright\arraybackslash\hspace{0pt}}p{(\columnwidth - 4\tabcolsep) * \real{0.4083}}
  >{\raggedright\arraybackslash\hspace{0pt}}p{(\columnwidth - 4\tabcolsep) * \real{0.2417}}
  >{\raggedright\arraybackslash\hspace{0pt}}p{(\columnwidth - 4\tabcolsep) * \real{0.3500}}@{}}
\toprule\noalign{}
\begin{minipage}[b]{\linewidth}\raggedright\hspace{0pt}\ignorespaces 
Model
\end{minipage} & \begin{minipage}[b]{\linewidth}\raggedright\hspace{0pt}\ignorespaces 
Linear
\end{minipage} & \begin{minipage}[b]{\linewidth}\raggedright\hspace{0pt}\ignorespaces 
Processed
\end{minipage} \\
\midrule\noalign{}
\endhead
\bottomrule\noalign{}
\endlastfoot
Quantum kernel, angle encoding (selected on validation) & 0.930 & 0.932 \\
Matched closed-form classical kernel & 0.930 & 0.933 \\
RBF support vector machine (best on validation) & 0.934 & 0.932 \\
Logistic regression & 0.929 & 0.930 \\
Random forest & 0.913 & 0.906 \\
Gradient boosting & 0.913 & 0.909 \\
k-nearest neighbors & 0.898 & 0.908 \\
Support vector machine on all 39 features & 0.935 & 0.917 \\
\end{longtable}}

\hypertarget{discussion}{%
\section{4. Discussion}\label{discussion}}

\hypertarget{what-the-chain-costs-a-reader-trained-on-its-output}{%
\subsection{4.1 What the chain costs a reader trained on its output}\label{what-the-chain-costs-a-reader-trained-on-its-output}}

A presentation chain with a logarithm, a percentile window and 8-bit quantization left the detection of this mass nearly unchanged. The registered comparison gave a loss of 0.018 for one reader, which rests on the configuration that validation chose for the processed form. The other two readers, the lesion contrast and every single step gave no loss. The steps explain why. A logarithm keeps the order of the pixel values, and undoing it restores the linear image; the window clips 1.5\% of the pixels; and 256 levels are enough for a mass whose signal is spread over thousands of pixels. For a finding of this size, the common account of processed images as degraded data does not hold.

\hypertarget{form-not-information}{%
\subsection{4.2 Form, not information}\label{form-not-information}}

The same chain is far from harmless when the reader is not retrained. In the companion study, the boosting reader of this paper was trained on the linear form, frozen, and shown the same test patches in other forms: its AUC fell from 0.921 to 0.447 on processed input and returned to 0.913 once the gray scale was turned back {[}30{]}. Taken together, the two studies place the cost of processing in the match between training and deployment, not in the information that the image carries. This has three practical consequences.

First, archives of processed images are a sound basis for training, at least for masses of this size, and 8-bit linear storage is as good as 16-bit. Second, a model should meet in deployment the form it was trained on, and the form should be checked before the model runs. The attributes for this check exist in DICOM headers today: presentation intent, pixel intensity relationship and its sign, bits stored and compression. Third, datasets gain most from a description of the processing applied. A known transfer function can be undone or reproduced, whereas an unknown one cannot, whatever the number of bits.

\hypertarget{quantum-kernels-at-the-same-input}{%
\subsection{4.3 Quantum kernels at the same input}\label{quantum-kernels-at-the-same-input}}

The registered comparison placed simulated quantum kernels level with the best classical kernel on both forms, with narrow intervals. The selected kernel is one whose behavior a closed-form expression predicts, which gives a fast way to choose encodings and bandwidths before any circuit is run. The ZZ maps gain from bandwidths below the registered grid, so finer bandwidths, trainable circuits and hardware execution on this input are the natural next steps, with the values reported here as noise-free references.

\hypertarget{limitations-and-future-work}{%
\subsection{4.4 Limitations and future work}\label{limitations-and-future-work}}

\begin{enumerate}
\def\labelenumi{\arabic{enumi}.}
\tightlist
\item
  Simulated images, one mass and a representative chain. The mass has a radius of 5.0 mm, and the chain has no local contrast processing. Microcalcifications, whose size approaches the pixel pitch, and masses of lower contrast may respond differently. Clinical images available in both forms, with the vendor's own transfer function, are the next test.
\item
  Readers and task. The readers combine fixed features with classical classifiers at a known location. A learned reader trained on the pixels of both forms, which is part of the registration, and whole-image detection follow.
\item
  Precision. With AUCs above 0.90 the headroom is 0.065. The intervals exclude losses larger than 0.031 for the primary reader and 0.007 for the other two; smaller effects need a harder task or a larger cohort.
\item
  Secondary endpoints. Density recovery is a four-class label rather than a volumetric measurement, and the quantum arms are 8-qubit kernels in exact simulation. A cohort with a continuous density reference and larger circuits are the extensions.
\end{enumerate}

\hypertarget{appendix-a-deviations-from-the-registration}{%
\section{Appendix A: Deviations from the Registration}\label{appendix-a-deviations-from-the-registration}}

\begin{itemize}
\tightlist
\item
  Test size. The registration projected 360 test cases; the stratified split gives 352 (22 of the 75 phantoms in each stratum).
\item
  Processing steps. The registration names the two image forms only. The step tests and the inversion were pre-specified in the amendment.
\item
  Reader of the steps. The registered step program used gradient boosting. The amendment asks for the reader of the primary comparison, so both are reported; the runs with that reader followed those with boosting.
\item
  Learned reader. A small convolutional network on the pixels was registered. It has not been run on the patch set used here.
\item
  Density endpoint. Agreement statistics for a continuous density were registered. M-SYNTH gives a four-level label, so accuracy and rank correlation are reported.
\item
  Quality index. The registered index needs acquisition values that M-SYNTH does not give; seven whole-image statistics take its place.
\item
  Comparators of the quantum arms. Random forest, k-nearest neighbors, logistic regression and further kernels were added to the registered set, which makes the comparison stricter.
\end{itemize}

\hypertarget{disclosures}{%
\section{Disclosures}\label{disclosures}}

All authors are employees of Qanary Inc., a company developing mammography screening software. A.T. and M.Y.E.H. are named inventors on a pending US patent application (no. 19/876,140), assigned to Qanary Inc., that describes an input-quality metric incorporating resolution, bit depth and acquisition provenance. The authors declare no other competing interests.

This work was supported by Qanary Inc.~internal funds. Qanary Inc.~employs all authors, who designed the study, ran and interpreted the analysis, wrote the manuscript and decided to submit it, with full access to all data and code. M-SYNTH is public and the code is released, so the analysis can be reproduced independently.

\hypertarget{code-data-and-materials-availability}{%
\section{Code, Data, and Materials Availability}\label{code-data-and-materials-availability}}

The patches in both forms, the split files with their SHA-256 digests, the analysis programs, the per-case scores, every result file quoted in this article, the registration with its amendment, and the figure script are available on Zenodo {[}31{]}. Version 3 of the deposit holds the data and results reported here and replaces versions 1 and 2, whose patches had been cut at wrong coordinates. The source images are the public M-SYNTH dataset {[}23{]}. All runs used one 4-core computer with Python 3.10.12, NumPy 2.2.6, SciPy 1.15.3, scikit-learn 1.7.2 and pandas 2.3.3.

\hypertarget{acknowledgments}{%
\section{Acknowledgments}\label{acknowledgments}}

The authors thank the creators and maintainers of M-SYNTH and VICTRE and of the open-source scientific Python software used in this work.

\end{document}